\documentclass[12pt]{article}

\usepackage[utf8]{inputenc}
\usepackage[T1]{fontenc}
\usepackage{lmodern}
\usepackage[canadian]{babel}
\usepackage[babel=true]{microtype}

\usepackage[dvipsnames,svgnames]{xcolor}
\definecolor{darkblue}{rgb}{0.0,0.0,0.6}
\definecolor{defcolour}{rgb}{0.6,0.3,1}
\definecolor{Green}{RGB}{142, 208, 129}
\definecolor{MC1}{HTML}{4ed1c8}
\definecolor{invertedApricot}{RGB}{128, 51, 0}
\definecolor{camBlue}{RGB}{132, 198, 166}

\definecolor{twilight}{HTML}{433D75}
\definecolor{cherry}{HTML}{CD2449}
\definecolor{amaranth}{HTML}{770026}
\definecolor{bordeaux}{HTML}{470B1E}
\definecolor{sage}{HTML}{6BAB73}
\definecolor{fern}{HTML}{4E724C}
\definecolor{grape}{HTML}{6963A4}
\definecolor{grapefruit}{HTML}{F97E7E}

\definecolor{maroon}{RGB}{80,0,0}    
\definecolor{navy}{RGB}{0,0,80}      
\definecolor{darkgreen}{RGB}{0,60,0} 

\usepackage{amsmath, amssymb, amsfonts, amsthm, amscd, mathtools, commath}
\usepackage{newtxmath}
\usepackage{amstext, array}
\usepackage{dsfont}
\usepackage{ytableau}
\numberwithin{equation}{section}
\usepackage{booktabs,array,tabularx,longtable}



\newtheoremstyle{defstyle}
  {}{}{\normalfont}{}{\color{maroon}\bfseries}{.}{ }
  {\color{amaranth}\thmname{#1}~\thmnumber{#2}\thmnote{ (#3)}}

\newtheoremstyle{thmstyle}
  {}{}{\itshape}{}{\color{navy}\bfseries}{.}{ }
  {\color{bordeaux}\thmname{#1}~\thmnumber{#2}\thmnote{ (#3)}}

\newtheoremstyle{exstyle}
  {}{}{\normalfont}{}{\color{darkgreen}\bfseries}{.}{ }
  {\color{fern}Ex~#2\thmnote{ (#3)}}

\theoremstyle{defstyle}
\newtheorem{definition}{Definition}[section]

\theoremstyle{thmstyle}

\theoremstyle{exstyle}

\usepackage{graphicx, float, standalone, pict2e, epic, epstopdf, subcaption}
\usepackage{tikz-cd}
\usetikzlibrary{quantikz2, arrows.meta, decorations.pathmorphing,
  backgrounds, positioning, fit, trees, shapes}

\tikzstyle{mutable}=[inner sep=0.5mm,circle,draw,minimum size=2mm]
\tikzstyle{frozen}=[inner sep=0.5mm,rectangle,draw]
\tikzstyle{marked}=[inner sep=0.5mm,circle,draw,fill=black!50]

\usepackage[pdflang=en-UK, colorlinks, urlcolor=amaranth, linkcolor=fern, citecolor=sage]{hyperref}
\usepackage{cleveref}

\usepackage{algorithm}
\usepackage{algpseudocode}

\usepackage{fancyhdr}
\usepackage{titlesec}

\newcommand{\sectionrule}{%
  \vspace{0.5em}%
  \noindent{\color{gray!60}\rule{\linewidth}{0.8pt}}\par%
}

\titleformat{\section}
  {\normalfont\fontsize{16pt}{18pt}\bfseries\color{amaranth}}
  {}
  {0pt}
  {}
  [\vspace{-0.5em}\sectionrule]

\titleformat{\subsection}
  {\normalfont\large\bfseries\color{cherry}}
  {} % no label
  {0pt}
  {}

\titleformat{\subsubsection}
  {\normalfont\normalsize\bfseries\color{grapefruit}}
  {}
  {0pt}
  {}

\usepackage{enumitem}
\usepackage{pifont}

\newlist{checklist}{itemize}{1}
\setlist[checklist]{label={}, left=1.5em, itemsep=0.5em}
\usepackage{listings}
\usepackage[a4paper, margin=1in, headheight=14pt]{geometry}

\fancyhfoffset[L]{0pt}
\fancyhfoffset[R]{0pt}

\makeatletter
\def\@setauthors{%
  \begingroup
  \def\thanks{\protect\thanks@warning}%
  \trivlist
  \centering\footnotesize \@topsep30\p@\relax
  \advance\@topsep by -\baselineskip
  \item\relax
  \author@andify\authors
  \def\\{\protect\linebreak}%
  \authors
  \ifx\@empty\contribs
  \else
    ,\penalty-3 \space \@setcontribs
    \@closetoccontribs
  \fi
  \endtrivlist
  \endgroup
}

\def\@settitle{%
  \begin{center}%
    \normalfont\Large\bfseries
    \@title
  \end{center}%
}
\makeatother

\usepackage{commands}

\title{\textbf{Predicting Bivariate Bicycle Code Performance}}
\author{
Colin Krawchuk, Tiffany Duneau
\\\\
Quantinuum, Oxford, UK
\\
firstname.lastname@quantinuum.com
}

\begin{document}

\maketitle
\begin{abstract}
Comparing quantum error-correcting codes can be costly, often requiring an impractical number of decoding trials. In order to screen candidate codes more efficiently, in this work we study how structural features can be used to distinguish bivariate bicycle codes and estimate their logical error rates. We first consider pairs of both equivalent and distinct codes with matching structural summaries. We find that two pseudoweight features derived from the check matrices distinguish most inequivalent pairs and agree on all equivalent pairs. We then combine these features with the structural summaries in a decision tree model to rank candidate codes by logical error rate. Our results show that the predicted rankings correlate well with those obtained from decoding simulations, even for codes constructed from unseen group presentations. We also find that supplementing structural features with a small number of decoding trials improves ranking and best-code selection at the higher physical error rate considered, but is more useful for screening out poor candidates at the lower rate. Overall, our proposed minimal feature sets and models provide a fast initial estimate of code quality to enable faster automated code discovery.
\end{abstract}

\section{Introduction}

Evaluating every candidate in a code search can require many decoding trials. To identify promising candidates, we propose lightweight structural features for bivariate bicycle (BB) codes and compare models that use these features to predict logical error rates.

While initial work on error correcting codes relied on expert domain knowledge and carefully hand-crafted examples \cite{kitaev_fault-tolerant_2003}, the field has moved towards algebraic constructions that produce parametrised families with desirable properties \cite{kovalev_quantum_2013, tillich_quantum_2014, panteleev_degenerate_2021}. We focus on one such family, the bivariate bicycle codes introduced in~\cite{bravyi2024memory}. This parametrisation, alongside the advent of agentic AI, has led the discovery of new quantum error correcting codes to become increasingly automated. While valid candidate codes can be suggested much faster than before, a bottleneck remains when it comes to evaluating their quality. One measure of detecting whether a code performs well requires quantifying the distance of the code, which is an NP hard problem to solve even approximately \cite{kapshikar_hardness_2023}. More practically, estimating the expected performance of the code under simulated noise models requires many repeated decoder evaluations to gather statistics, which is infeasible to perform for every candidate code.

A fast initial estimate of the logical error rate could address this bottleneck by narrowing the search and allowing more decoding trials to be spent on the most promising candidates. To this end, we first examine which inexpensive features can distinguish between codes with similar constructions. We then investigate the performance of specific model architectures for estimating the logical error rate.

Several recent works have explored related ideas: \cite{chengyu2026bayesian} construct a surrogate model to guide a Bayesian optimisation over BB codes, while \cite{sella_designing_2026} pre-train code embeddings to be used in a reinforcement learning setup. \cite{cruz-benito_evolutionary_2026} uses a multi-tiered evaluation system, in which only codes reaching a threshold value of $kd^2/n$ are retained for decoder evaluation. 
Towards this, the recent paper~\cite{schneider_distance_2026} proposes a neural network that predicts the minimum distance $d$ of candidate BB codes, using a feature set similar to one of ours.
\\
\paragraph{}
In this work, we present a selection of lightweight features and models that can be used to estimate the logical error rate (LER) under simulated noise. As a first step, we test whether the features distinguish codes with different Tanner graphs while agreeing on equivalent presentations. Via constructing an adversarial dataset of inequivalent codes with matching summary features, we conclude that $n, k, d$ and broad tanner-graph summary statistics are typically insufficiently detailed to distinguish between inequivalent codes. 
While not all distinct pairs with clashing features exhibit a significant difference in logical error rate, we find around $10\%$ of code pairs differ in LER by at least $0.1$ over adversarially matched pairs.
We present two candidate models that perform well on the distinguishing task. 
The Fourier cross-spectrum uses all known presentations of each Tanner graph. At the threshold reported in \autoref{tab:structural-discrimination}, it separates all $335$ distinct pairs and none of the $265$ equivalent pairs. Alternatively, one round of 2-WL on the $X$--$Z$ check-overlap graphs separates $259$ distinct pairs and agrees on all equivalent pairs.

Secondly, we investigate the capacity for models to predict the logical error rate of unseen codes, as well as to select the best candidate from a pool of similar codes. For these tasks, we find that a basic code summary augmented with two pseudoweight features performs well whilst remaining efficient to compute. 
When the physical error rates are relatively high ($0.07$ in this work), our results show that access to a small number of decoder samples can help improve the model accuracy.
In general, we find that these simple models retain high performance, and even out-perform more involved models on our dataset.

\section{Background}
We provide a brief overview of the Bivariate-Bicycle code construction. The two defining supports of a BB code determine the check matrices used for decoding and the Fourier data used in several of our features.

\begin{definition}\label{def:BB_code}
A bivariate bicycle (BB) code is defined by a direct product of cyclic groups $G=\mathbb Z_\ell\times\mathbb Z_m$ and a pair of supports $A,B\subseteq G$. We refer to the pair $(\ell, m)$ and the choice of $A$ and $B$ as a presentation of the code. 

Each support element $g $ in $A$ or $B$ determines a translation action $x \mapsto x + g$ on $G$. As a result, the sets $A$ and $B$ define binary sums of cyclic translation matrices, which we also write as $A$ and $B$. 

Recall, a Calderbank-Shor-Steane (CSS) code has check matrices $H_X$ and $H_Z$ satisfying
\[
H_XH_Z^{\mathsf T}=0 \quad (\text{over } \mathbb F_2).
\]
The CSS check matrices for a BB code are
\[
H_X = [A \mid B], \qquad H_Z = [B^{\mathsf T} \mid A^{\mathsf T}].
\]
Since translations in $G$ commute, we have $AB=BA$, which gives the CSS condition
\[
H_XH_Z^{\mathsf T}=AB+BA=0 \quad (\text{over } \mathbb F_2).
\]
The code has block length $n=2\ell m$ and encodes $k$ logical qubits, where
\[
k=n-\rank_{\mathbb F_2}(H_X)-\rank_{\mathbb F_2}(H_Z).
\]
\end{definition}
Each row represents a check while each column represents a physical qubit. A one in the $ij^{\mathrm{th}}$ matrix entry means that the $i^{\mathrm{th}}$ check acts on the $j^{\mathrm{th}}$ qubit. Each check has weight $|A|+|B|$, which is the number of qubits it acts on. The original construction from~\cite{bravyi2024memory} takes $|A|=|B|=3$, while we also consider codes with four terms in each support.

The Tanner graph associated with a code presentation has one vertex for each qubit and one for each check. Each check carries an $X$ or $Z$ label and is joined to the qubits on which it acts. The Tanner graph thus captures the logical structure of the code, and each graph typically admits multiple code presentations.

For a fixed decoder, we write $p_L(C,p)$ for the LER of code $C$ when each physical qubit has error probability $p$.
BB codes can be efficiently decoded with belief propagation (BP) methods, which use check outcomes, called the syndrome, to estimate the error probability on each qubit and propose a correction. If BP fails to converge, we use a second decoder. In our simulations, we use localised statistics decoding (LSD) as the fallback. Ordered statistics decoding (OSD) is another option~\cite{panteleev_degenerate_2021}.

\section{Data and tasks}

We now construct two datasets of BB codes. In the first, we compare codes that share basic parameters, such as length and the number of logical qubits, to see whether the features can tell them apart. In the second, we use pools of candidate codes to test whether the features help us find codes with low logical error rates.

\subsection{Structural pairs}
The adversarial collection contains $993$ code presentations. Supports have three terms in both $A$ and $B$ for $678$ presentations, and four terms in both for $315$.
We consider a pair of codes \textit{equivalent} if their
Tanner graphs agree after relabelling the qubits and checks (which includes interchanging the $X$ and $Z$ checks), and \textit{distinct} otherwise. 
To construct the distinct pairs, we match presentations based on their scalar, Tanner graph and Fourier-power summaries.
The codes in this dataset are arranged into $335$ distinct pairs and $265$ equivalent pairs as controls. 

We match all pairs on the number of logical qubits $k$ and additionally require the codes in each distinct pair to have the same \((\ell,m)\) pair.
We note that distinct presentations can still have the same measured LER. 
Among the $993$ presentations, $632$ have $k=0$ and are thus trivial. The majority of these codes occur as examples of truly equivalent pairs.
Fourteen distinct pairs are also matched on $(n,k,d)$.

\subsection{Sampled pools}
This second dataset is intended to represent a more typical distribution of codes that may be encountered as part of a discovery process.
The sampled dataset contains $1488$ codes across $124$ pairs $(\ell,m)$. For each pair, we sample a pool of $12$ codes. To sample a code instance, three elements of $G$ are sampled without replacement for $A$ and independently for $B$. 
We only retain codes that encode four logical qubits ($k=4$) and remove duplicate constructions. When two remaining presentations are equivalent, we keep one representative. The resulting codes have block lengths from $144$ to $540$.

The dataset is split into folds $a$--$e$, constraining each pool to a single fold while approximately balancing the overall distribution of measured LERs across the folds. 
Folds $a,b,c$ supply training codes, $d$ supplies validation codes, and $e$ supplies unseen test presentations. 
Before training, we set aside two codes from each training pool to form a second test set $f$.
Test $e$ contains $288$ codes from $24$ pools whose values of $(\ell,m)$ are absent from training. In test set $f$, the codes are new but the pairs $(\ell,m)$ are represented in training. 
Both physical error rates use the same pool construction.

\begin{figure}[H]
    \centering
    \includegraphics[width=0.47\linewidth]{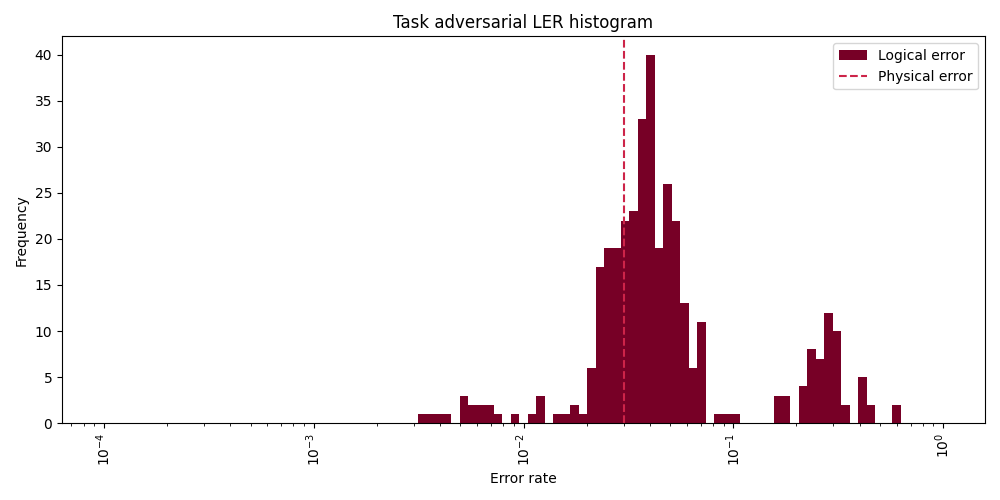}\hfill
    \includegraphics[width=0.47\linewidth]{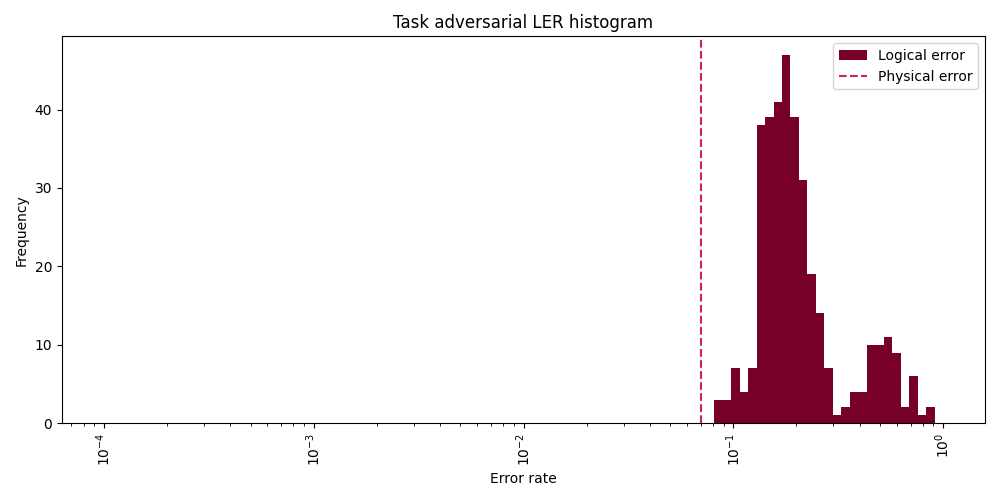}\\
    \includegraphics[width=0.47\linewidth]{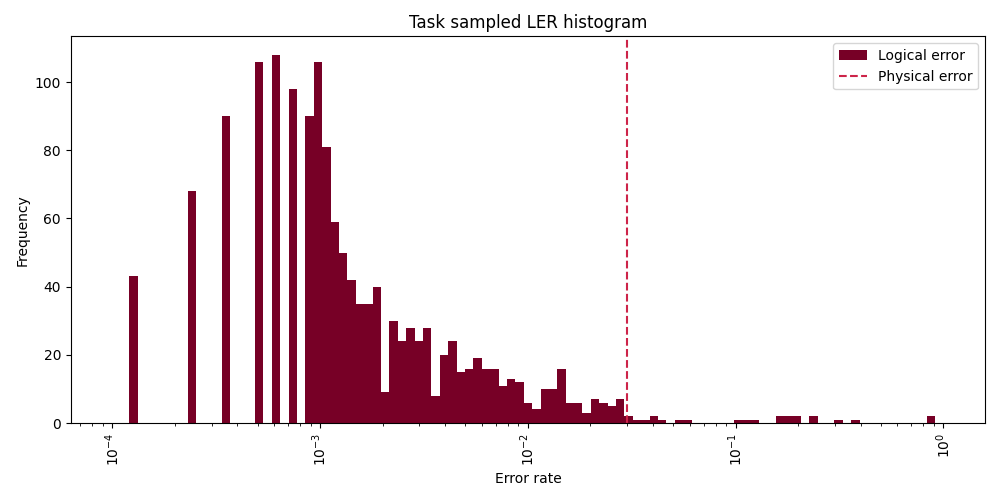}\hfill
    \includegraphics[width=0.47\linewidth]{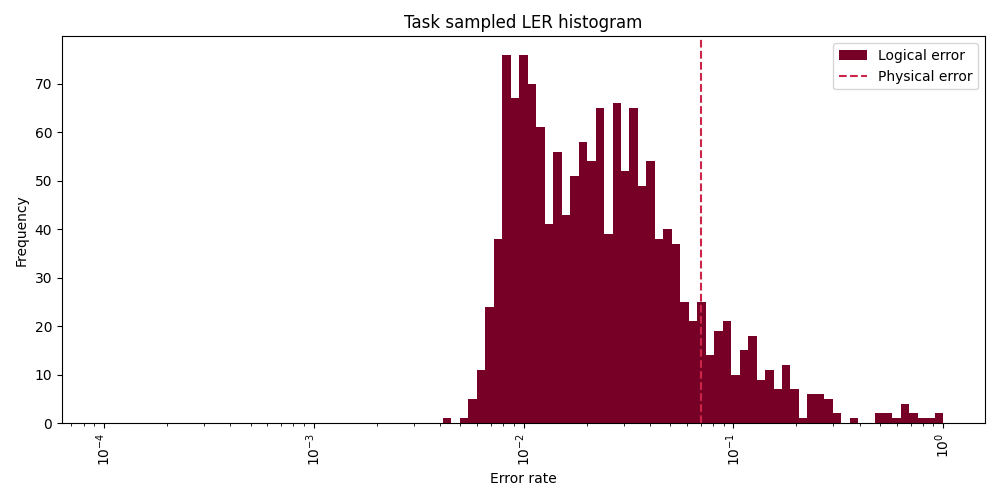}\\
    \includegraphics[width=0.47\linewidth]{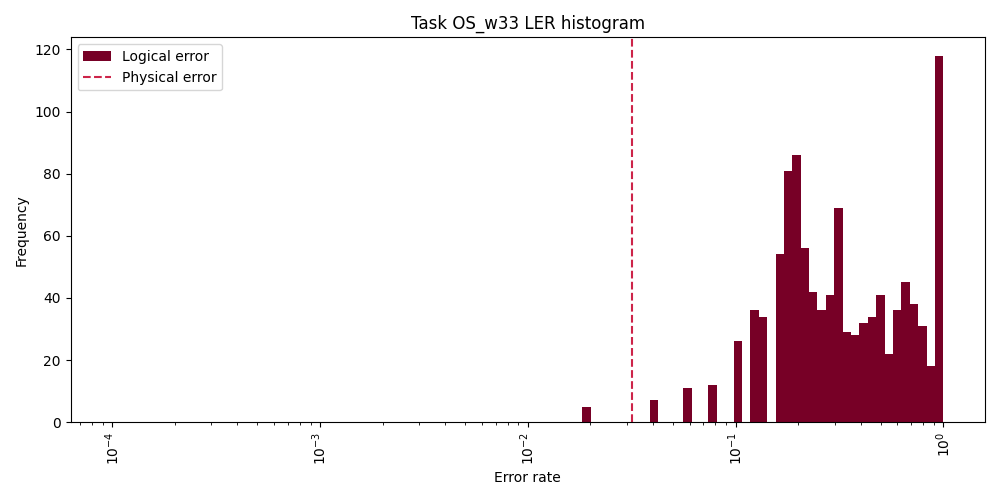}\hfill
    \includegraphics[width=0.47\linewidth]{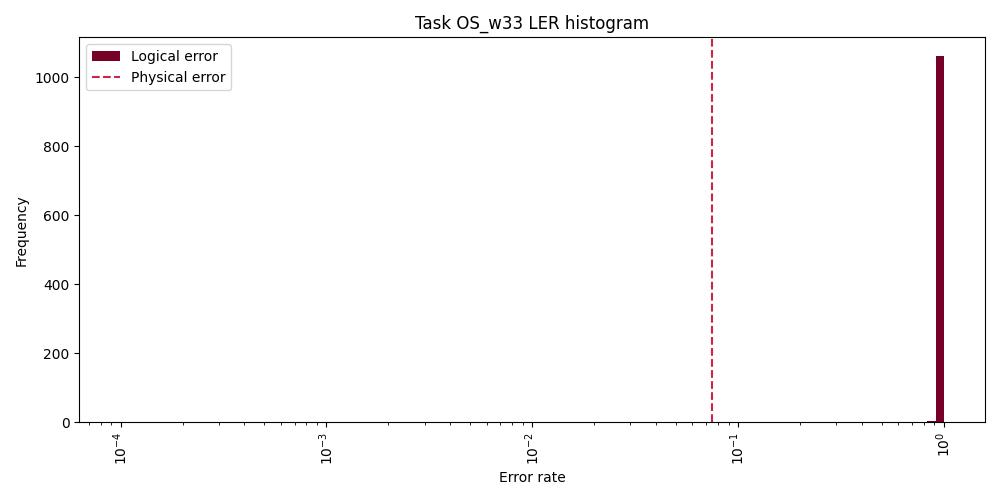}
    \caption{Logical error rate distributions. Rows: adversarial codes, randomly sampled codes, and $1068$ unique codes from the external subset of~\cite{sella_designing_2026} after symmetry deduplication and the restriction to three terms in each support. Columns: lower and higher physical error rates, respectively. External rates are $0.0316$ and $0.0750$.}
    \label{fig:ler-distributions}
\end{figure}

The logical error rate distribution for each dataset and physical error rate selection is displayed in \autoref{fig:ler-distributions}. We additionally include a selection of codes taken from \cite{sella_designing_2026}. To obtain this dataset, we retained only codes with three terms in each support, giving a check weight of six, which resulted in 1068 distinct codes. 

\subsection{Tasks and metrics}

The primary quantity of concern for candidate codes is the logical error rate, which we estimate under simulated noise by repeated decoding trials. In both the structural and sampled datasets, errors are drawn independently for each qubit. Each of $X$, $Y$ and $Z$ occurs with probability $p/3$, and no error occurs with probability $1-p$. A $Y$ error contributes to both the $X$ and $Z$ components, giving each component a marginal error probability of $2p/3$.

We decode the two components separately. For each component, we run up to $50$ BP iterations and use order-zero LSD if BP fails to converge. A trial fails if the error remaining after correction in either component changes the encoded information. The measured LER is the fraction of failures over $8192$ trials per code at $p\in\{0.03,0.07\}$.

The external BB-code data of~\cite{sella_designing_2026} uses $50$ BP--OSD trials per code and physical error rates of $0.0316$ and $0.0750$. While we include this dataset as a point of comparison to our work, their absolute logical error rates are not compared with ours.

\paragraph{}
We consider three subtasks on the generated datasets:

\paragraph{Structural discrimination}
The first task considers whether a given feature set can separate two code presentations. We use the structural pair dataset, and count correctly separated distinct pairs and falsely separated equivalent pairs. For this task, the labels indicate whether each pair is equivalent and we do not use measured LERs for model training. 

\paragraph{Ranking}
Next, we turn to tasks where the goal is to estimate code performance, for instance as part of a code discovery loop.
We use predicted LERs to rank the codes in each sampled pool. By construction, codes within the same pool share the same $(\ell,m)$.
We write $\widetilde p_L(C,p)$ for a model's LER prediction. We measure mean squared error (MSE) and coefficient of determination ($R^2$) across the test codes, and average the Spearman correlation between predicted and measured LER across the pools.

\paragraph{Selection}
Finally, we also consider the task of selecting the best code candidate from a pool of similar codes. We use the same sampled dataset and pools as for the ranking task.
Each model outputs one code $\widehat C$ chosen from each pool $\mathcal P$. A selection is a hit if the chosen code attains the minimum measured LER in its pool. We also report mean regret, where the regret of a selection is given by
\[
\operatorname{regret}(\widehat C)=\widehat p_L(\widehat C,p)-\min_{C\in\mathcal P}\widehat p_L(C,p).
\]

Here $\widehat p_L$ is the measured LER. Selection can use a LER estimate or a within-pool score. Note that models trained for the ranking task can also be applied to the selection task, but not vice-versa.

\section{Structural discrimination}
For this task, we compare the discrimination capacity of features directly, as well as whether a model can learn the appropriate separations given these features as input. If two codes have identical feature vectors, a deterministic predictor that scores each code separately necessarily gives both codes the same score. A pairwise classifier uses the two vectors to decide whether the presentations are equivalent.

\subsection{Features}
We consider the following feature sets. 

\paragraph{Exact} 
These features combine deterministic code summaries in a single feature vector.
We report $\log n$, $\log(1+k)$, the code rate $k / n$, and the pair ($\ell, m$) as a scalar summary block.
Normalised four and six-cycle counts for $H_X,H_Z$ and symmetric Fourier-power summaries of $A,B$ form the power block, and we report Tanner spectral summaries as a final tanner block. 
Note that `exact' refers to the deterministic computation of the summaries, rather than their capacity to recover the full code. In particular the tanner block reports only summary statistics rather than the full graph details.
When reporting distribution summaries, the min, max, mean, and optionally percentile values are concatenated into a fixed length block.

\paragraph{PW2}

We assign each qubit a weight between zero and one and fix the weight of one particular qubit $a$ at one. For each check, the weight of any one qubit cannot exceed the sum of the weights of the other qubits in that check. We minimise the total weight $\sum_j\omega_j$ subject to $\omega_a=1$, with $0\leq\omega_j\leq1$ and the inequalities
    \[
    \omega_j\leq\sum_{j'\in N(i)\setminus\{j\}}\omega_{j'}
    \qquad (j\in N(i)).
    \]
Here $N(i)$ is the set of qubits on which check $i$ acts.
The \textit{pseudoweight} is $\Omega_a:=\sum_j\omega_j$, where the sum ranges over qubits.
For each check matrix we solve this problem twice, choosing $a$ first from the left half of the columns and then from the right columns. The PW2 features are then the minimum and mean of the four pseudoweights. ExactPW2 combines the Exact and PW2 features. The pseudoweight and fundamental cone inequalities used here originate from classical coding theory~\cite{zumbragel2010pseudocodeword}.

\paragraph{Cross-summary} 
These features (referred to as Xsummary in the plots) extend the Exact features with Fourier statistics that depend on both $A$ and $B$. 
Represent the supports $A$ and $B$ by indicator functions on $G$. 
At the frequency indexed by a character $\chi$ of $G$, their Fourier transforms are
\[
\widehat A(\chi)=\sum_{a\in A}\chi(a),
\qquad
\widehat B(\chi)=\sum_{b\in B}\chi(b).
\]
The individual power spectra are
\[
|\widehat A(\chi)|^2,
\qquad
|\widehat B(\chi)|^2.
\]
Expanding $|\widehat A(\chi)|^2$ gives $\sum_{a,a'\in A}\chi(a-a')$, which is the Fourier transform of the counts of differences within $A$, and similarly for $B$. To retain the relative phase between the two supports, we use the cross-spectrum
\[
X_{AB}(\chi)=\widehat A(\chi)\,\overline{\widehat B(\chi)}.
\]
The inverse Fourier transform of $X_{AB}$ counts differences between an element of $A$ and an element of $B$,
\[
c(g)=\#\{(a,b)\in A\times B:a-b=g\}.
\]

For a single normalised presentation, we condense each scaled power spectrum into its mean, minimum, maximum and percentiles across characters. We take the same summaries for the pointwise mean and absolute difference of the two powers, and for the real part, imaginary part and modulus of the scaled cross-spectrum $X_{AB}$. These summaries, together with the covariances between the quantities, give a feature vector of fixed length.

\paragraph{Chain embedding}
Taking inspiration from \cite{chengyu2026bayesian}, we compute features from the chain complex of each code.
We use three representations: The first captures which checks act on which qubits. The other two describe the homology and cohomology of the code
using representatives of logical $X$ and logical $Z$ operators, respectively.
We allow 16 features for each node type, which are randomly initialised. Four message passing layers are applied, where the transformations applied depend on the relation type.
The final node embeddings for each view are aggregated per node type, and distribution summary statistics are recorded to obtain a fixed length embedding.
Additionally, we include the size of each representation and statistics of the node degrees.
Note that the obtained features are \textit{not} trained.

\paragraph{Expansion 18}
This feature set expands the base Exact features with 18 additional inputs.
For both check matrices $H_X$ and $H_Z$, we form connected qubit subsets of sizes $2$, $4$, and $8$. 
We measure $E(S)=|N(S)|/(\bar{d}|S|)$, where $N(S)$ is the set of adjacent checks and $\bar{d}$ is the mean qubit degree. At each size, we retain the mean, tenth percentile, and minimum, for a total of $18$ inputs.

\paragraph{DPBR}
These features combine basic code features ($\log(n)$, $k$, $k / n$, $\ell$, $m$) (also present in the exact feature block) with statistics of
the power spectra and check matrices. We concatenate the mean, standard deviation, minimum, maximum and quantiles of the power spectra $P(A)$ and $P(B)$, their pointwise minimum $\min(P(A),P(B))$ and maximum $\max(P(A),P(B))$, as well as the singular values of $H_X$ and $H_Z$.

\subsection{Models}
To extract similarity scores, we use both direct comparisons of input feature vectors and the models described below.

\paragraph{Baseline $kd^2/n$}
This scalar is typically used as an initial indication of code performance, in the absence of logical error rate estimates \cite{cruz-benito_evolutionary_2026}. As the code distance $d$ is expensive to compute, we only report this metric on a subset of 14 pairs. 

\paragraph{Maximum absolute error}
As a secondary baseline, we consider the maximum of the point-wise absolute differences between the feature vectors for both codes: $\max(|x - y|)$. This adapts a more typical strict comparison to allow for a tunable threshold.

\paragraph{Exact pairwise XGBoost}
A paired feature vector is constructed by concatenating $|x-y|$, $\min(x,y)$, and $\max(x,y)$, where $x, y$ are the respective Exact feature embeddings for the two codes. Exchanging $x$ and $y$ leaves the resulting vector unchanged. We train an XGBoost classifier on these vectors to predict graph equivalence. 

\paragraph{Graph-orbit cross-spectrum}
For each known presentation of a given Tanner graph, we apply the group automorphisms, translate each support to its canonical position and consider both orders of $A$ and $B$. For each choice, we record the real and imaginary parts of the cross-spectrum at every character. We take the lexicographically
smallest of these feature vectors, each of length $2|G|$.
Note that these inputs are different from the Cross-Summary features described above:
the cross-summary features pool Fourier data across the characters of a single normalised presentation, while the graph-orbit cross spectrum retains the full spectrum for the presentation selected above. 

\paragraph{$X$--$Z$ overlap 2-WL}
Let $C=H_XH_Z^{\mathsf T}$ (over $\mathbb{Z}$). The entry $C_{ij}$ counts the shared qubits of $X$-check $i$ and $Z$-check $j$. Since the $X$ and $Z$ checks commute, we have that $C_{ij}=0$ over $\mathbb{F}_2$.
We now construct a bipartite \textit{overlap graph} that has $C$ as its weighted adjacency matrix. Using one presentation per code, we apply one round of two-dimensional Weisfeiler--Leman refinement to the disjoint union of the two overlap graphs. Finally, we compare the histograms of colours on ordered pairs within each graph.

\paragraph{Paired decoder-effect posterior}
Rather than inspecting the induced code graph directly, here we compare the
two codes under the same sequence of simulated physical errors.
Fix a list of physical error events, and denote a logical failure event as $1$ (and $0$ otherwise). Each trial gives one of four outcomes, 00, 01, 10 or 11. Only 01 and 10 contribute to the difference in measured LERs, since these are the trials where just one code fails.
We estimate the probability that the LERs differ by more than one percentage point by adding $1/2$ to each of the four counts and using these adjusted counts as the parameters of a Dirichlet distribution for the outcome probabilities.
This comparison can help identify distinct pairs for which the two codes perform similarly under the decoder. We fix the physical error rate at the higher rate of $0.07$ when sampling the error events.

\begin{figure}[h]
    \centering
    \includegraphics[width=0.45\linewidth]{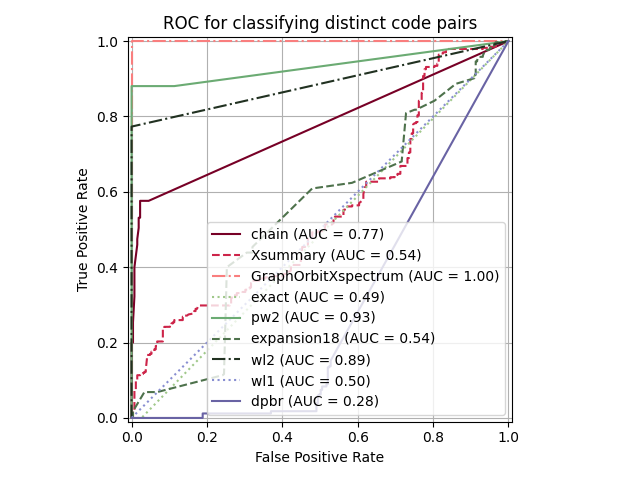}\hfill
    \includegraphics[width=0.54\linewidth]{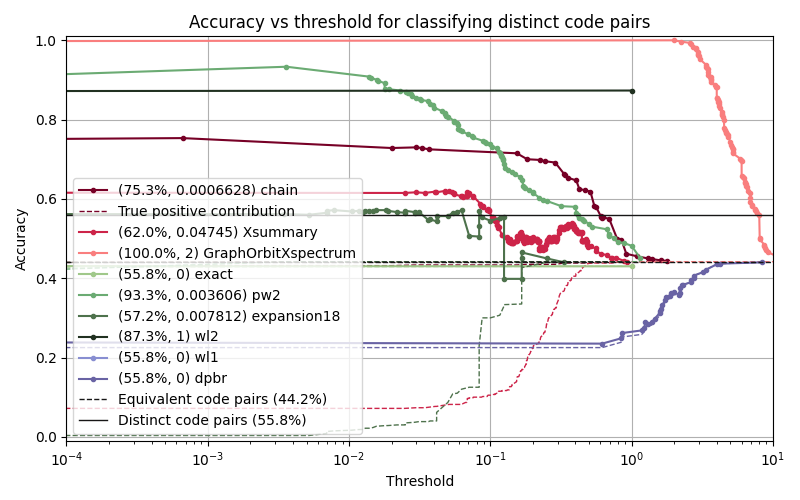}
    \caption{(left) Receiver operating characteristic curves for the feature sets and models in \autoref{tab:structural-discrimination}. The area under the curve (AUC) is reported per model. (right) Accuracy as a function of the threshold value. Black lines mark the thresholds for the equivalent and distinct pairs alone, and we report the maximum accuracy reached for each model with the corresponding threshold. The dataset is not balanced. The accuracy contribution from the correctly classified equivalent code pairs alone is plotted as a dashed line. The distinct label is positive. When the model threshold is exactly 0 all codes are marked distinct, leading to a peak accuracy of $55.8\%$. We do not report this threshold in the table.
    }
    \label{fig:clash-roc-1}
\end{figure}

\subsection{Results}

\autoref{tab:structural-discrimination} reports the performance of the models on the structural pairs, with receiver operating characteristic curves plotted in \autoref{fig:clash-roc-1}. By construction of the dataset, the Exact features are unable to distinguish the different pairs. For entries where $d$ is computed, the scalar $kd^2/n$ also fails to separate distinct pairs, again by design.
We do not report the XGBoost model performance over this dataset, as we found that the models overfit the data. In particular, these models improved upon the raw feature comparisons by effectively learning to predict which code presentations were likely to occur as part of equivalent pairs via the information provided by $\min(x, y)$.

\begin{table}[h]
    \centering
    \begin{tabular}{lrrr}
        \toprule
        Fingerprint & Distinct separated & Equivalent separated & ROC AUC \\
        \midrule
        Exact features             & {\color{cherry}$0/335$} & $7/265$ & {\color{cherry}$0.487$} \\
        Expansion 18 features      & $334/335$ & {\color{cherry}$257/265$} & $0.538$ \\
        Cross-summary features     & $324/335$ & {\color{cherry}$217/265$} & $0.543$ \\
        PW2 features               & $295/335$ & {\color{fern}$0/265$} & $0.934$\\
        DPBR features              & {\color{fern}$335/335$} & {\color{cherry}$265/265$} & {\color{cherry}$0.279$}\\
        Chain features             & $193/335$ & $6/265$ & $0.774$ \\
        \midrule
        Graph-orbit cross-spectrum  & {\color{fern}$335/335$} & {\color{fern}$0/265$} & {\color{fern}$1.000$}\\
        One-round overlap 2-WL      & $259/335$ & {\color{fern}$0/265$} & $0.887$ \\
        \hline
        Paired decoder-effect (128) & $193/335$ & $11/265$ & $0.759$ \\
        Paired decoder-effect (256) & $197/335$ & $14/265$ & $0.758$ \\
        \bottomrule
    \end{tabular}
    \caption{
    Structural discrimination on the adversarial pairs. A separation of equivalent presentations is an error.
    When multiple decision thresholds are available, we report the area under the receiver operating characteristic curve, and report separations for the threshold achieving the highest accuracy. A distinct pair is considered a positive label.
    The graph-orbit cross-spectrum
    uses the known equivalent presentations of each code.
    }
    \label{tab:structural-discrimination}
\end{table}

The best performing model is the graph-orbit cross-spectrum, which separates the dataset perfectly.
Computing this feature vector is however costly due to the required normalisation over the graph orbit. Overlap 2-WL separates $259$ distinct pairs without separating any equivalent controls and it only requires one presentation per code.

Next, the chain embedding separates $193$ distinct pairs and falsely separates $6$ equivalent controls. However, after analysing the distinct pairs assigned equivalent embeddings, we see that almost all such clashes occur between codes with a mean absolute difference in measured LER below $3 \times 10^{-5}$, which is well below the dataset mean that lies above $0.01$ at the physical error rates considered.
Recall that the model was not trained on this task. This suggests that the model's symmetries are already capturing much of the relevant signal.

\begin{figure}[t]
    \centering
    \includegraphics[width=0.49\linewidth]{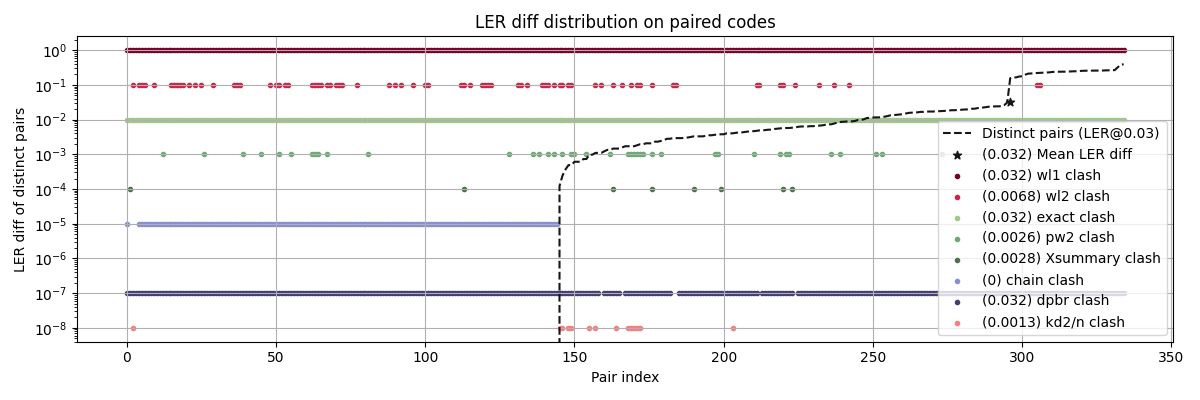}\hfill
    \includegraphics[width=0.49\linewidth]{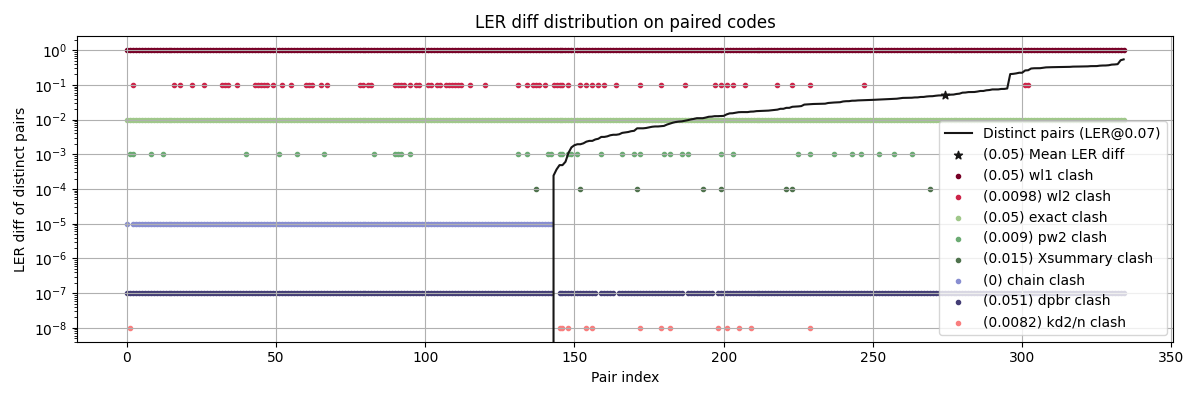}
    \\
    \includegraphics[width=0.49\linewidth]{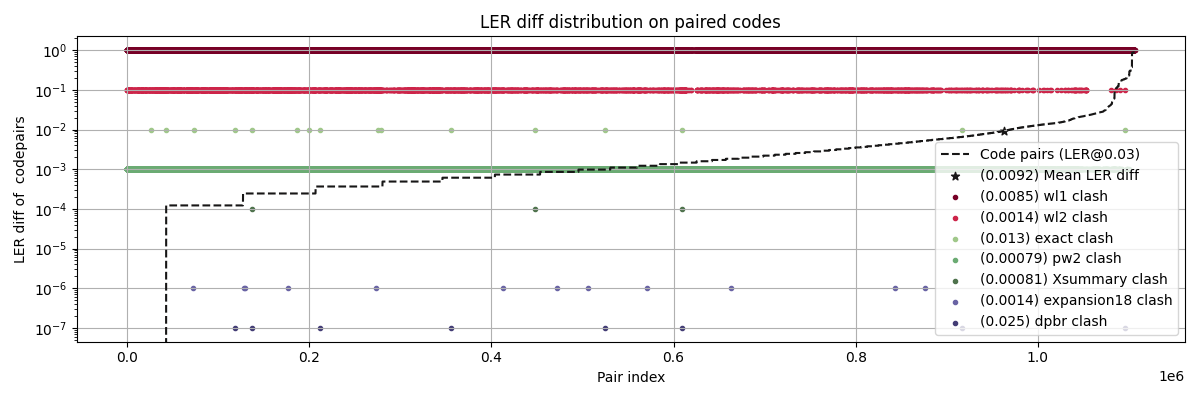}\hfill
    \includegraphics[width=0.49\linewidth]{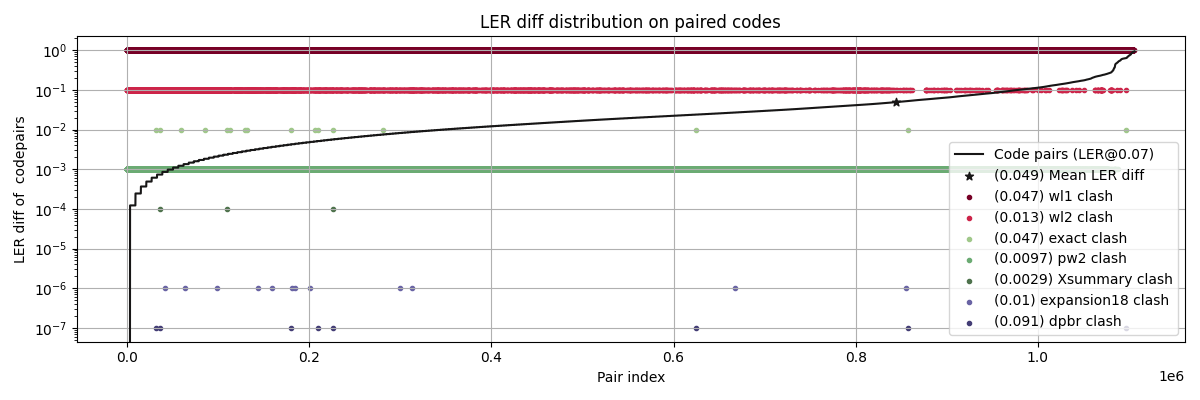}
    \\
    \includegraphics[width=0.49\linewidth]{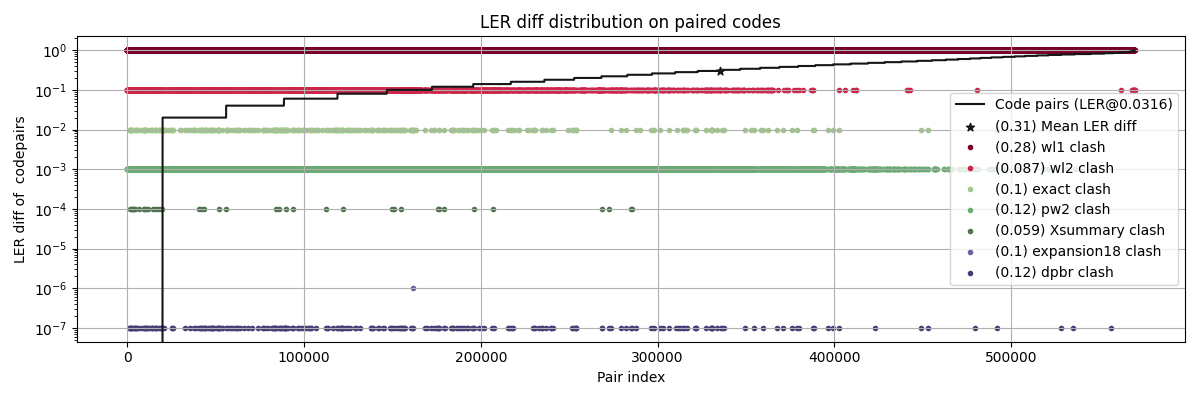}\hfill
    \includegraphics[width=0.49\linewidth]{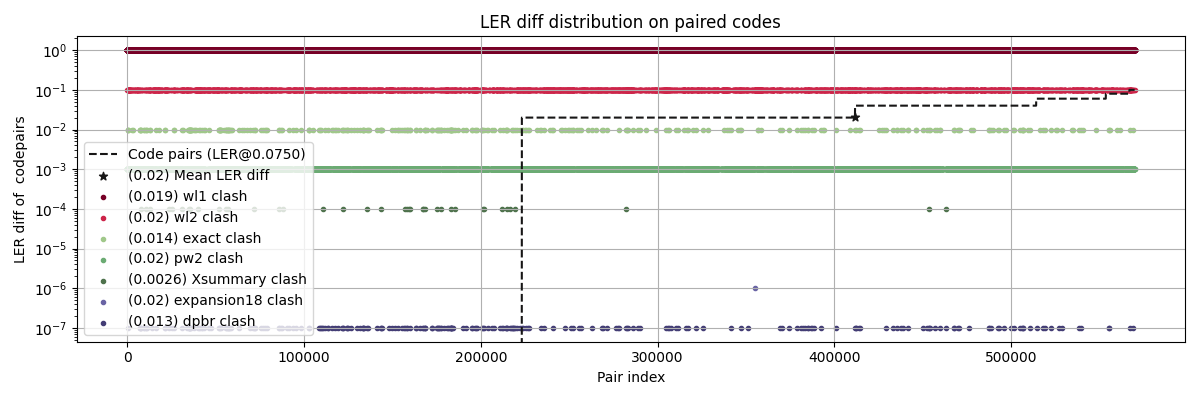}
    \caption{
    Magnitude of LER differences between distinct pairs in the structural discrimination dataset (top), and all pairs in the sampled dataset (middle), for physical error rate $0.03$ (left) and $0.07$ (right). The bottom row displays clashes in the external dataset \cite{sella_designing_2026} at physical error rate $0.0316$ (left) and $0.0750$ (right).
    The absolute LER difference between each pair is plotted as a line. On the structural discrimination dataset, certain pairs had no difference in LER. 
    For each feature set, a point marks a clash, meaning that corresponding entries of the feature vectors differ by less than $10^{-10}$. The mean LER difference for pairs with a clash is reported in the legend, and the overall dataset mean is plotted as a point.
    }
    \label{fig:clash-ler-diffs}
\end{figure}

The paired decoder-effect model performs similarly to the chain features, and the number of trials considered did not have a significant effect on the quality. This is likely due to the distribution of LER differences across the distinct pairs encountered:
of code pairs considered, only about half of the pairs had a LER difference above $0.001$, while the LER resolution is $0.0078$ (respectively $0.0039$) with $128$ ($256$) paired trials.
The LER difference between pairs is visualised in \autoref{fig:clash-ler-diffs}.

\paragraph{}

\begin{figure}[h]
    \centering
    \includegraphics[width=0.8\linewidth]{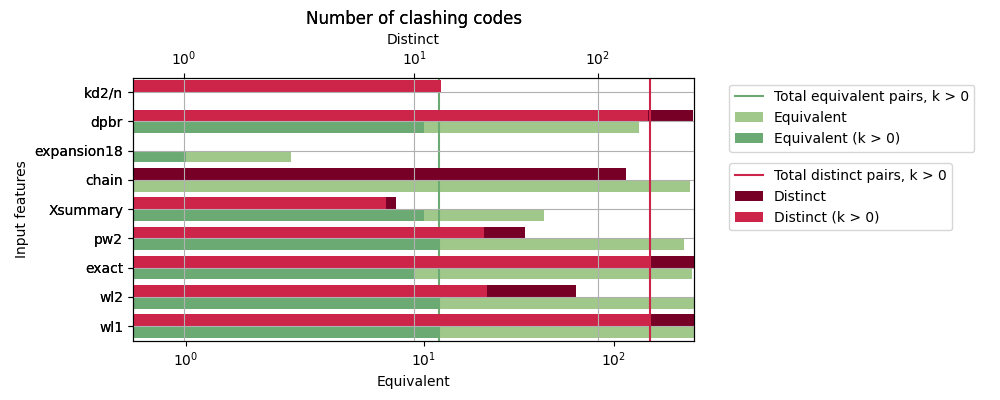}
    \caption{Number of clashing pairs in the structural discrimination dataset. We also report statistics for a pruned dataset where all codes have $k >0$. A clash is reported when all entries in the input feature vectors are within a threshold tolerance of $10^{-10}$. An ideal feature set exhibits clashes on exactly the equivalent code pairs and no others.}
    \label{fig:clash-pair-counts}
\end{figure}
\begin{figure}[h]
    \centering
    \includegraphics[width=0.48\linewidth]{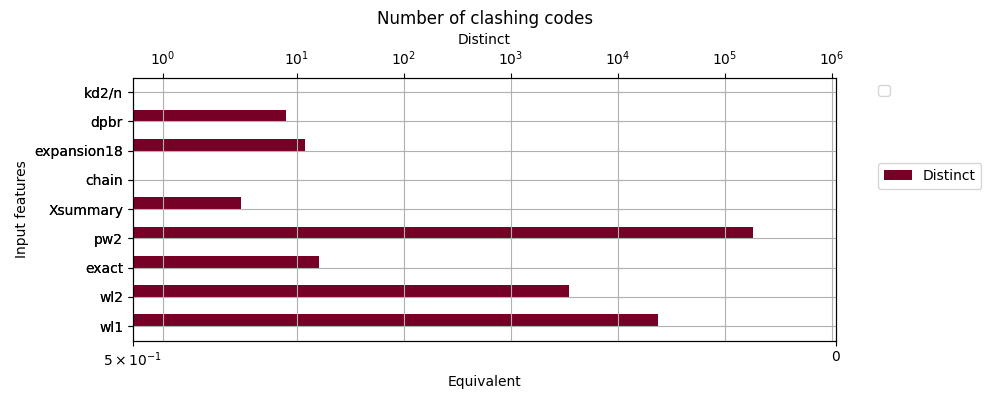}\hfill
    \includegraphics[width=0.48\linewidth]{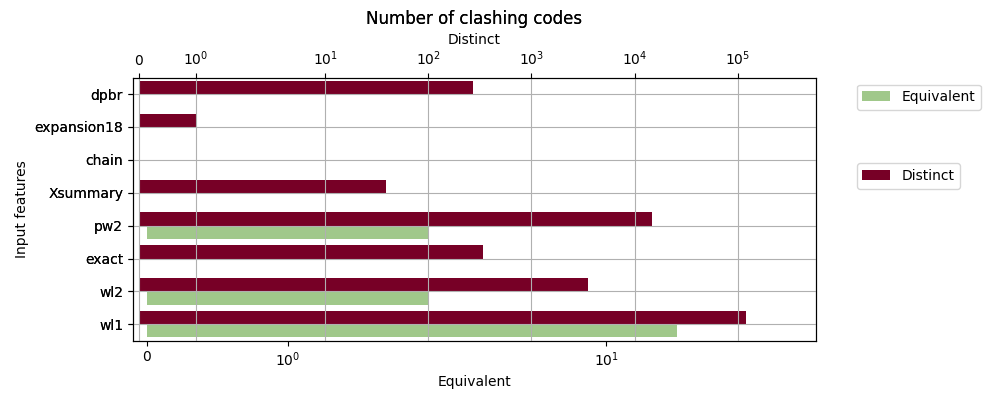}

    \caption{Count of code pairs with a clash under each candidate feature set: our sampled dataset (left) and data sampled from \cite{sella_designing_2026} (right). Equivalent clashes are reported in light green while distinct clashing codes are plotted in red. We report clashes at threshold $10^{-10}$ over all possible code pairs in the dataset. There are no equivalent codes in the sampled dataset by construction.}
    \label{fig:clash-counts}
\end{figure}

We next compare the feature vectors directly, using the same tolerance for
every feature set. We say that two feature vectors $a$ and $b$ \textit{clash} if their pointwise difference satisfies 
$$\max(|a[i] - b[i]|)_i < 10^{-10}.$$
This acts as a baseline for the fitted models in \autoref{tab:structural-discrimination}, in that these models can potentially learn to cluster the input features to improve the number of equivalent codes correctly identified. 
\autoref{fig:clash-pair-counts} shows the number of clashing feature vectors 
over the paired structural discrimination dataset, while \autoref{fig:clash-counts} reports the clashes across the entire sampled pool dataset used for the ranking and selection tasks. We additionally plot the absolute LER differences between code pairs with a feature clash in \autoref{fig:clash-ler-diffs}.
We note that tanner and power features clash maximally by construction on the structural discrimination dataset, but typically show fewer clashes on the more representative sampled dataset. These sets along with the scalar features comprise the Exact feature set.

Certain clashes over the structural pairs dataset involve codes that encode no logical qubits. In such cases, a clash is less relevant as such codes are likely to be discarded independently. Most of these codes feature as the equivalent controls. For the cross-summary features, the majority of separated equivalent pairs involved $k=0$ codes. Restricting to the subset where $k>0$, we find only two falsely separated codes.

Overall the Expansion 18 features exhibited the fewest clashes on the structural dataset, followed by the chain embedding (for pairs with $k>0$) and cross-summary features.
On the sampled dataset, the expansion features encounter a small number of clashes, while the chain features exhibit none. Among all pairs in the sampled pools, the clash rate is $1.4\times10^{-5}$ for the Exact features and $3.4\times10^{-3}$ for the scalar block alone.

We find that for most feature sets, the mean absolute LER difference among pairs with a clash is slightly smaller than the mean over all pairs in the dataset, though in many cases these remain similar. The cross summary features were reliably below the mean for all datasets considered, while the PW2 features had smaller differences on both the structural and sampled datasets. The chain features showed the smallest difference on the structural discrimination dataset, and did not clash at all on the other datasets.

\section{Ranking and selection}

\subsection{Models}
We compare several models for ranking and selection using the structural features from the previous section. 

\paragraph{Baseline}
As a baseline for the ranking task, we compare the mean measured LER of the training codes, which predicts the same LER for every test code.
For selection, we report expected hits and regret under uniform selection among the 12 candidates in each pool of test set $e$. Counting one observed-best candidate per pool gives $24/12=2$ expected hits across the 24 test pools. If a pool has $b$ tied minima and all count as hits, it contributes $b/12$ expected hits.

\paragraph{XGBoost}
Given a choice of input features, we train depth-two gradient boosted trees via the XGBoost package \cite{chen_xgboost_2016}. Each successive tree corrects
errors in the preceding predictions. We select a low depth to keep the models lightweight, and select either 260 or 400 trees depending on the task.
We consider both regression with MSE objective against log LER values, as well as ranker models trained with normalised discounted cumulative gain (NDCG) loss using regret as the importance metric.

\paragraph{Chain-embedding}
We wrap the fixed chain feature embedding of the previous task with a Gaussian process (GP) to estimate LER rates over the latent space induced by the embeddings.
We first use ridge regression to predict the logarithm of the measured
LER from the fixed chain features. We then fit a GP with a Matérn-$5/2$ covariance function to the residuals.
For LER prediction, we consider the exponentiated GP posterior mean.
The selection variant draws 20,000 log-LER samples for each candidate code, counts which candidate has the lowest value in each draw, and selects the candidate with the largest estimated probability of performing best.

Additionally, we adapt code from \cite{chengyu2026bayesian} to produce chain embeddings trained for the specific task. These features are then either directly passed as inputs into a multilayer perceptron (MLP), or wrapped with a GP. The features and wrapper are trained concurrently. Both models predict the logarithm of the measured LER. The same model is adapted to both ranking and selection tasks by selecting the candidate with lowest predicted LER.

\paragraph{DPBR}
This model explicitly takes the structure of the BP-LSD decoder into account, for a finer grained decomposition of the LER value.
We estimate the LER separately for trials in which BP converges and trials in which a second decoder is needed. We train three models to estimate how often BP fails to converge $f_0$, how often a logical error remains when LSD is used $q_0$, and how often a logical error remains when BP converges $b_0$. A fourth model is used to predict the LER directly.

We use depth-2 XGBoost trees, trained over the logit values. All four models share the same input features for a given code candidate. For the DPBR results in the tables, these are the ExactPW2 features.
Weighting the two conditional failure rates by how often each case occurs gives
\[
\tilde p_L=\widehat f\,\widehat q+(1-\widehat f)\widehat b.
\]

Denote the base model as DPBR-0, which uses the three initial
estimates in this expression without running the decoder on the new code.
We call the model that predicts the LER directly DPBR-Prior. Although similar to the direct XGBoost models described above, DPBR-Prior fits the logit of the measured LER, while the ordinary XGBoost LER regressor fits the logarithm of the measured LER. We therefore report the performance separately.

We additionally consider models augmented with a small selection of decoder trials applied to the code: DPBR-16 and DPBR-64 use $16$ and $64$ decoding trials per candidate, respectively.
Each new-code trial records whether BP converged and whether a logical error remained after decoding.
We give each initial estimate $u_0\in\{f_0,q_0,b_0\}$, the same weight as $\kappa$ trials, with $\kappa\in\{16,64\}$. We observe $s$ events in $t$ relevant trials and add a half-count to each outcome. The updated probability is
    \[
    \widehat u=\frac{s+\kappa u_0+1/2}{t+\kappa+1}.
    \]

\begin{table}[bh]
    \centering\small
    \setlength{\tabcolsep}{4pt}
    \begin{tabular}{lrrrrr}
    \toprule
    Model & $R^2$ & MSE & Spearman & Hits & Regret \\
    \midrule
    Baseline & $-0.100$ & $0.004184$ & -- & $0.09$ & $0.030986$ \\
    \hline
    Chain GP* (ranking) & $0.372$ & $0.002390$ & $0.287$ & {\color{cherry}$0.08$} & $0.011403$ \\
    Chain MLP* (ranking) & $0.109$ & $0.003390$ & $0.154$ & $0.12$ & $0.021266$ \\
    Chain GP (ranking) & {\color{cherry}$-37.041$} & {\color{cherry}$0.144682$} & $0.296$ & $0.21$ & $0.013585$ \\
    ExactPW2 XGBoost (ranking) & $0.422$ & $0.002199$ & $0.718$ & $0.29$ & {\color{sage}$0.002121$} \\
    ExactPW2 DPBR-prior (ranking) & $0.427$ & $0.002178$ & $0.716$ & $0.29$ & $0.002309$ \\
    ExactPW2 DPBR-0 (ranking) & $0.315$ & $0.002606$ & $0.712$ & $0.38$ & $0.004481$ \\
    ExactPW2 DPBR-16 (ranking) & $0.524$ & $0.001809$ & $0.766$ & $0.38$ & $0.002482$ \\
    ExactPW2 DPBR-64 (ranking) & {\color{sage}$0.763$} & {\color{sage}$0.000902$} & $0.787$ & {\color{sage}$0.42$} & $0.002650$ \\
    \hline
    ExactPW2 XGBoost (selection) & -- & -- & $0.719$ & $0.29$ & $0.002197$ \\
    ExactPW2 XGBoostRanker (selection) & -- & -- & $0.728$ & $0.25$ & $0.003784$ \\
    Chain GP (selection) & -- & -- & $0.301$ & $0.21$ & $0.013606$ \\
    Chain GP* (selection) & -- & -- & -- & {\color{cherry}$0.08$} & $0.017975$ \\
    Exact, Exact18 SDMix4 (selection) & -- & -- & $0.700$ & $0.29$ & $0.002986$ \\
    ExactPW2 SDMix4 DPBR-prior (selection) & -- & -- & $0.712$ & $0.21$ & $0.002823$ \\
    ExactPW2 SDMix4 DPBR-0 (selection) & -- & -- & $0.710$ & {\color{sage}$0.42$} & $0.004155$ \\
    ExactPW2 SDMix4 DPBR-16 (selection) & -- & -- & $0.725$ & $0.29$ & $0.003047$ \\
    ExactPW2 SDMix4 DPBR-64 (selection) & -- & -- & {\color{sage}$0.788$} & $0.29$ & $0.002823$ \\
    \bottomrule
    \end{tabular}
    \caption{Results on unseen groups at physical error rate $0.07$. The upper block reports the LER predictors, and the lower block reports the selection variants. The Hits column gives the proportion of the 24 pools in which the model selects a code with the lowest measured LER. Lower MSE and regret are better. *Models adapted from \cite{chengyu2026bayesian}.}
    \label{tab:unseen-high}
\end{table}

Here $t$ represents the total number of trials, which depends on the probability being updated.
For the fallback number $f$, we count all trials. For $q$ we only count the trials where LSD was used, for the BP failure rate $b$, it is the number of trials where BP converged.

\paragraph{SDMix4}
This model aggregates the output of a selection of models to make the code prediction in the selection task more stable.
We consider both XGBoost and DPBR variants.
For the XGBoost variant, we train two sets of four regressor models. The regressors within each set share the same input features, and the two sets can use potentially different features. The DPBR variant uses four models trained on a common set of features.
To extract predictions over each candidate pool, we convert each model's within-pool ranks to normalised weights proportional to $\exp(-r/0.15)$, with the rank $r$ rescaled to $[0,1]$. 
We first average the weights within each set of four models. For XGBoost, we then average across the two sets. The candidate with the highest resulting weight is selected.

\begin{table}[bh]
    \centering\small
    \setlength{\tabcolsep}{4pt}
    \begin{tabular}{lrrrrr}
    \toprule
    Model & $R^2$ & MSE & Spearman & Hits & Regret \\
    \midrule
    Baseline & $-0.046$ & $0.000188$ & -- & $0.10$ & $0.003571$ \\
    \hline
    Chain GP* (ranking) & $-0.014$ & $0.000182$ & $0.213$ & $0.17$ & $0.001475$ \\
    Chain MLP* (ranking) & {\color{cherry}$-0.050$} & {\color{cherry}$0.000189$} & $0.153$ & $0.21$ & $0.001994$ \\
    Chain GP (ranking) & {\color{cherry}$-504903.846$} & {\color{cherry}$90.790711$} & $0.215$ & {\color{cherry}$0.04$} & $0.001801$ \\
    ExactPW2 XGBoost (ranking) & $0.060$ & $0.000169$ & $0.626$ & $0.21$ & $0.000458$ \\
    ExactPW2 DPBR-prior (ranking) & $0.116$ & $0.000159$ & $0.656$ & $0.25$ & $0.000453$ \\
    ExactPW2 DPBR-0 (ranking) & $0.043$ & $0.000172$ & $0.622$ & {\color{sage}$0.33$} & {\color{sage}$0.000412$} \\
    ExactPW2 DPBR-16 (ranking) & {\color{cherry}$-0.119$} & {\color{cherry}$0.000201$} & $0.132$ & {\color{cherry}$0.04$} & $0.002258$ \\
    ExactPW2 DPBR-64 (ranking) & {\color{sage}$0.598$} & {\color{sage}$0.000072$} & $0.276$ & {\color{cherry}$0.04$} & $0.001887$ \\
    \hline
    ExactPW2 XGBoost (selection) & -- & -- & $0.624$ & $0.21$ & $0.000463$ \\
    ExactPW2 XGBoostRanker (selection) & -- & -- & $0.600$ & $0.17$ & $0.000478$ \\
    Chain GP (selection) & -- & -- & $0.186$ & {\color{cherry}$0.08$} & $0.001770$ \\
    Chain GP* (selection) & -- & -- & -- & $0.12$ & $0.001750$ \\
    Exact, Exact18 SDMix4 (selection) & -- & -- & $0.599$ & $0.17$ & $0.001007$ \\
    ExactPW2 SDMix4 DPBR-prior (selection) & -- & -- & {\color{sage}$0.664$} & $0.29$ & $0.000443$ \\
    ExactPW2 SDMix4 DPBR-0 (selection) & -- & -- & $0.612$ & $0.29$ & $0.000498$ \\
    ExactPW2 SDMix4 DPBR-16 (selection) & -- & -- & $0.122$ & {\color{cherry}$0.04$} & $0.002360$ \\
    ExactPW2 SDMix4 DPBR-64 (selection) & -- & -- & $0.203$ & {\color{cherry}$0.08$} & $0.001444$ \\
    \bottomrule
    \end{tabular}
    \caption{Results on test set $e$ at physical error rate $0.03$. The pools, model blocks and metrics are as in \cref{tab:unseen-high}. *Models adapted from \cite{chengyu2026bayesian}.}
    \label{tab:unseen-low}
\end{table}

\subsubsection{Model selection and training}
For each regressor model, 5 model candidates are trained, and the best is selected using the reserved validation set $d$. The selection metric is spearman correlation between predicted and measured LERs for the ranking task, and regret (followed by best hits) for the selection task.
For SDMix4 and DPBR models, which aggregate multiple regressors, each inner model is the best of 5 candidates, and no further selection is performed on the aggregated models.
The ordinary XGBoost LER regressors and chain models fit $\log\max(\widehat p_L,10^{-12})$. 

The structural feature families also have separate selection task XGBoost regressors, and rankers trained with an NDCG objective. In the tables below, a ranking task LER predictor can be adapted to the selection task via selecting the lowest predicted LER in each pool. These cases share input features but have different fitted objectives, and are thus reported separately. For selection-only models, we do not report $R^2$ or MSE.

\begin{figure}[h]
    \centering
    \includegraphics[width=0.92\linewidth]{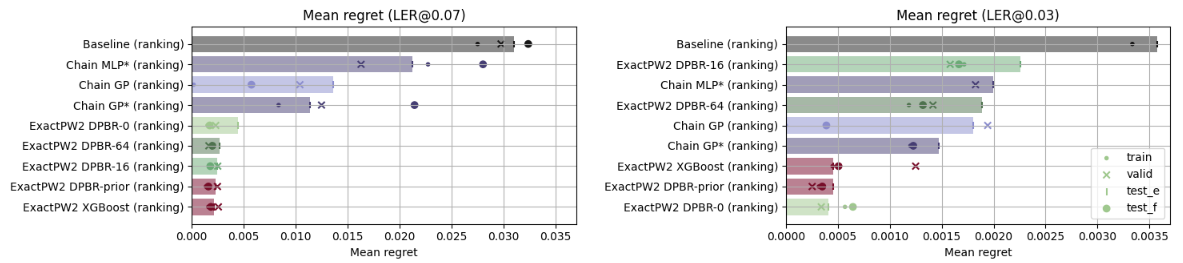}\\
    \includegraphics[width=0.92\linewidth]{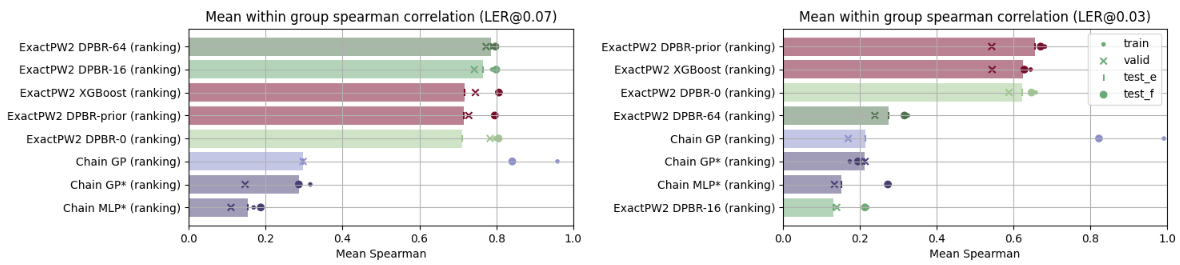}
    \includegraphics[width=0.92\linewidth]{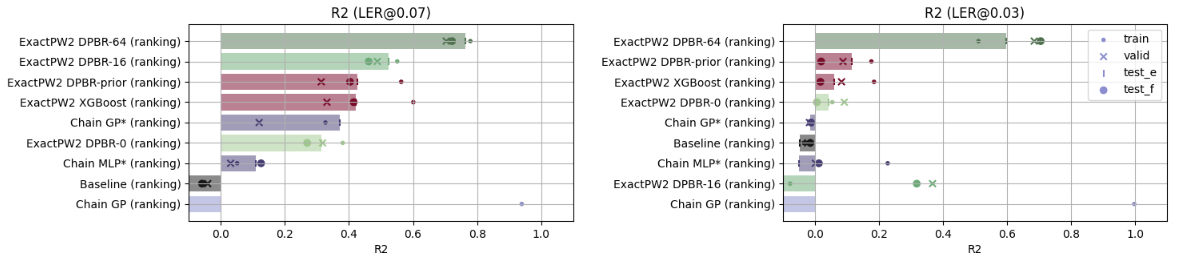}\\
    \caption{Ranking and LER regression metrics on training, validation, seen-group test $f$ and unseen-group test $e$ dataset splits, at physical error rates 0.07 (left) and 0.03 (right). 
    We plot the unseen test-$e$ scores as bars, and add points for the training, validation and seen-group test split $f$.
    }
    \label{fig:ranking-scores}
\end{figure}

\subsection{Unseen-group results}
\begin{figure}[th]
    \centering
    \includegraphics[width=\linewidth]{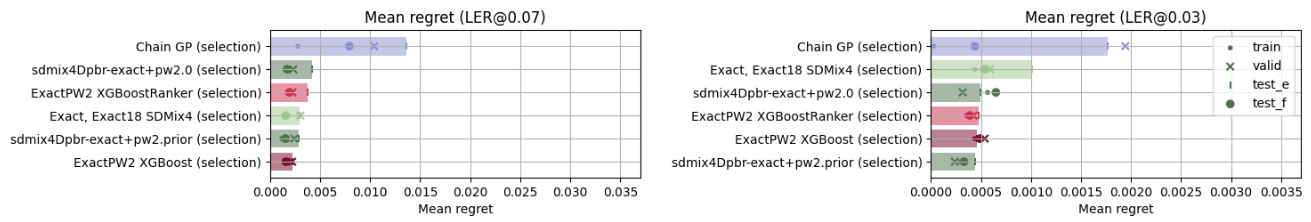}\\
    \includegraphics[width=\linewidth]{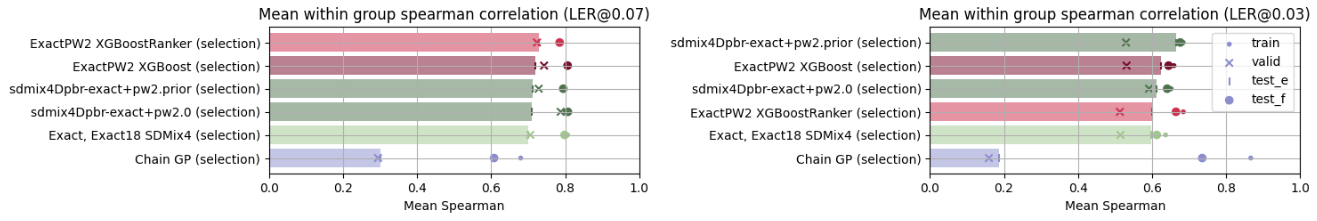}
    \caption{Mean regret (top) and mean within-pool Spearman correlation (bottom) for the selection models on all dataset splits at physical error rates of 0.07 (left) and 0.03 (right). The plots include SDMix4 combinations of DPBR models. Results for the individual DPBR models on test set $e$ appear in \cref{tab:unseen-high,tab:unseen-low}. The reported XGBoost models here are distinct from the regressor models in \cref{fig:ranking-scores}, obtained using a different validation metric.}
    \label{fig:selection-scores}
\end{figure}

We present the trained model outcomes for the ranking and selection tasks on the 24 pools in test set $e$. Each pool corresponds to a pair $(\ell, m)$ that was absent in training. \autoref{tab:unseen-high} and \autoref{tab:unseen-low} display the results over datasets computed from physical error rates of 0.07 and 0.03 respectively. The results are plotted for the ranking and selection tasks in \autoref{fig:ranking-scores} and \autoref{fig:selection-scores}. For comparison, \autoref{fig:ler-fits} shows the predicted and measured LERs for the DPBR models on test set $e$.

\subsection{Interpretation}
First, we discuss the chain models. Broadly, these either overfit to their training data, or failed to fit the data at all. 
As a result, they generalised poorly on the unseen groups, and several chain models give higher MSE than the constant baseline. Indeed, at $p=0.03$, the fixed chain GP gives an MSE of $90.79$. Since the measured LERs lie in $[0,1]$, an MSE above $1$ implies that some predictions fall outside this interval. Using the fixed chain features as input to the XGBoost model under-performed compared to other input features, achieving scores comparable to the Gaussian and MLP models.

On the other hand, we find that the other lightweight feature sets paired with the simple tree regression XGBoost model perform well on the ranking task, with spearman correlations around 0.6.
The best-performing model combined Exact and PW2 features. However, both feature importance analysis and the model comparisons suggest that PW2 contributes more to performance. Interestingly, PW2 exhibits one of the highest clash rates in the sampled dataset, while in the structural discrimination task it performed well at separating pairs with identical Exact features.

Having selected the strongest feature set over the simple models, we next turn to composite models. We start by comparing DPBR-Prior and DPBR-0 with the XGBoost regressor using the same Exact and PW2 features. The three models give similar rank correlations at both error rates, and DPBR-Prior is also close to XGBoost in MSE. DPBR-0 selects the best measured code in more pools at both rates but has higher mean regret at $p=0.07$.

\begin{figure}[H]
    \centering
    \includegraphics[width=0.48\linewidth]{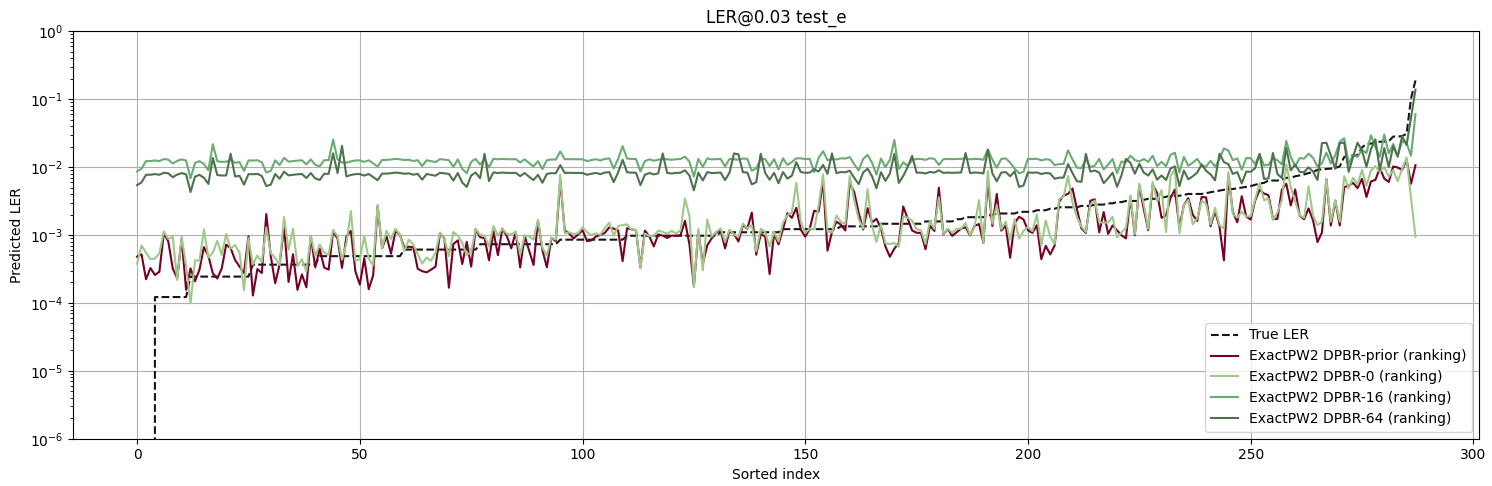}\hfill
    \includegraphics[width=0.48\linewidth]{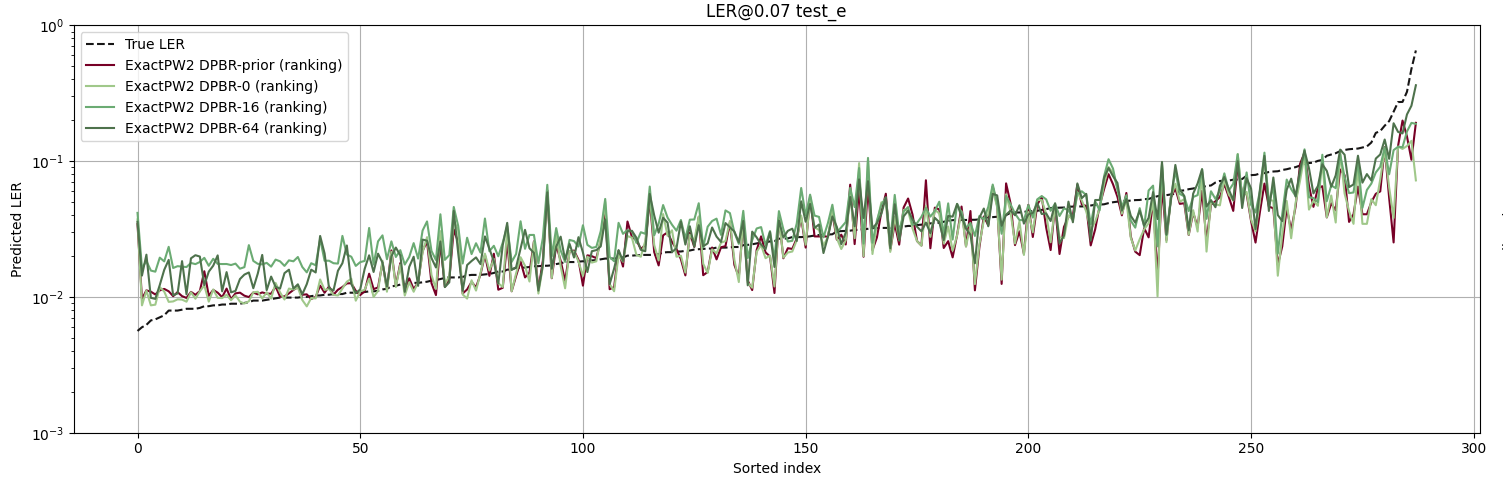}
    \caption{Predicted and measured logical error rates on the unseen-group test split $e$, ordered by measured rate at each physical error rate. The dashed line labelled \textit{True LER} shows the measured LER.}
    \label{fig:ler-fits}
\end{figure}

The effect of updating DPBR-0 with 16 or 64 decoding trials depends on the physical error rate considered.
At the higher rate, both 16 and 64 trials confer increasing improvements to the base model, and indeed the DPBR-64 model achieves the highest hit rate and Spearman correlation among the LER predictors. However, at the lower rate of $0.03$, predictions based on 16 trials are more variable. With 64 trials, the model estimates high LERs more accurately, while the loss of resolution among lower-LER codes leads to a lower Spearman correlation and higher regret.
This difference in performance can be attributed to the probability of an error being sampled within the allocated trial budget. About $4\%$ of sampled codes have measured LER above $1/64$ at the lower physical error rate, compared to about $64\%$ at $p=0.07$. With fewer logical failures in $64$-trials, the updates contain less information for separating candidates and the model tends to overestimate the LER of low-error codes. This can be seen in \autoref{fig:ler-fits}.

Finally, we turn to SDMix4. For the selection task, this does not improve over a single model trained for the same objective. Combining the rankings from several
DPBR models with SDMix4 gives similar results. Adding decoder trials increases the rank correlation at the higher physical error rate and lowers it at the lower rate.

\section{Conclusion}

Current approaches to BB code discovery face a trade-off between evaluating candidates accurately and screening them quickly enough to explore many codes. In this work we evaluated lightweight features and models for identifying promising candidates. In particular, we find that the two pseudoweight features give a compact summary that can match or exceed the performance of more elaborate feature sets.

We additionally benchmark the incidence of feature clashes between distinct codes on three datasets: an adversarially generated dataset, a randomly sampled dataset of our construction, and a matching subset of the data generated in \cite{sella_designing_2026}. We find that many distinct codes share the same PW2 features as well as WL-1 hashes. In the sampled pools, the corresponding LER gaps are smaller on average than the gaps across all pairs. The remaining features considered had negligible clash rates on the sampled datasets.

We believe these models could be useful at an intermediate stage of a tiered search, following the approach in~\cite{cruz-benito_evolutionary_2026}, to narrow the initial pool of candidate codes.
The relatively fast and lightweight training allows the models to be adjusted on the fly as more data is collected, while providing a strategy for allocating resources for expensive decoder trials and distance analysis to the most promising codes. 

In future work we may consider exploring other low-density parity-check (LDPC) code constructions ansatze, such as GALA, lifted-product constructions and more general two-block group algebra codes. For features defined on the check matrices, such as PW2, the same inequalities apply once we choose the qubits whose weights are fixed at one. Since the Fourier summaries use the two BB supports, extending them to other constructions would require identifying the corresponding algebraic inputs.

Overall, our findings suggest that lightweight features and models can effectively estimate logical error rates and rank candidate BB codes. These results support the use of similar features and models in guiding code discovery.

\bibliographystyle{alpha}

\clearpage
\bibliography{refs.bib}

\end{document}